\documentclass[
showkeys,	
reprint,	
amsmath,	
amssymb,	
amsfonts,	
aps,		
pre,%
groupedaddress,
superscriptaddress,
a4paper,%
nofootinbib,
eprint,		
final,		
preprintnumbers, 
]{revtex4-2}

\usepackage[tbtags]{mathtools}
\usepackage{amsmath,amsfonts,mathdots,amssymb,yfonts,calc}
\usepackage{graphicx,graphics,xcolor}
\usepackage{tabularx}
\usepackage{subcaption}

\usepackage{booktabs}
\usepackage{siunitx}
\usepackage{float}
\usepackage{tabularray}
\usepackage{multirow}
\usepackage{physics}
\usepackage{dcolumn}
\usepackage[utf8]{inputenc}  
\usepackage[T1]{fontenc} 
\usepackage{natbib}
\usepackage{booktabs}
\usepackage{hyperref}
\hypersetup{
    colorlinks=true,
    linkcolor=blue,
    filecolor=magenta,      
    urlcolor=blue!80,
    citecolor=cyan,
    linktocpage=true,
    breaklinks=false,
}
\begin{document}
\title{Horizon-Dependent Predictive Information and Optimal Stochastic Forcing}
\author{Vinesh Vijayan}
\email[]{vinesh.physics@rathinam.in}
\affiliation{Department of Science and Humanities, Rathinam Technical Campus, Coimbatore, India -641021}

\date{\today}

\begin{abstract}
Stochastic forcing can enhance or suppress event-specific
predictive information depending on the forecast horizon and forcing orientation. We derive a symmetric susceptibility matrix governing the weak-noise information response and determining optimal forcing covariances under a fixed diffusion budget. An exactly solvable two-dimensional stochastic rotation model demonstrates horizon-dependent information enhancement, suppression, and optimal-direction switching through differential attenuation of competing Fourier harmonics. An explicit harmonic-interference criterion characterizes information enhancement, while response signs and directional ordering persist under event-entropy normalization for sufficiently small observation contrast. These results establish an analytical connection between deterministic evolution, observation geometry, and directional stochastic forcing.
\end{abstract}

\maketitle
\pagestyle{plain}

\section{\label{s1}Introduction}
Predictability is a fundamental problem in nonlinear dynamics, stochastic processes, and complex systems. Although stochastic perturbations generally increase trajectory-level uncertainty, their influence on event-specific predictability need not be
uniformly detrimental. The predictability of a future event depends on the underlying dynamics, available initial-state information, observation geometry, and forecast horizon. Consequently, stochastic forcing can modify the statistical dependence between an initial precursor and a future event in ways that cannot be inferred from trajectory-level uncertainty alone.

The constructive role of noise in physical systems has been extensively investigated through stochastic resonance
\cite{gammaitoni1998} and noise-enhanced information transmission in bistable systems \cite{misono1998}, threshold arrays \cite{stocks2001,mcdonnell2007}, and binary communication channels \cite{chapeau2010}. Noise can also enable conditional recovery from deterministic collapse, facilitating probabilistic persistence in threshold-activated systems \cite{vijayan2025}.
These findings demonstrate that the physical consequences of stochastic forcing depend on its interplay with the underlying dynamics and the observable of interest.

Information theory provides a natural framework for quantifying statistical dependence \cite{shannon1948}, while predictive information connects temporal correlations with complexity and learning \cite{bialek2001}. Here, mutual information between
an initial precursor and a future binary event quantifies
event-specific predictability independently of a particular forecasting algorithm. Previous studies have investigated extreme-event predictability \cite{hallerberg2008}, while recent numerical investigations have reported forecast-horizon-dependent
changes in classification performance under stochastic
perturbations \cite{velichko2026}. These observations motivate a fundamental question: Can the same stochastic perturbation enhance predictive mutual information at one forecast horizon while suppressing it at another?

A further consideration is the directional structure of
stochastic forcing. Matrix-valued derivatives of mutual
information have been investigated in Gaussian channels
\cite{palomar2006}, while information exchange between stochastic trajectories has been studied through path-based approaches \cite{reinhardt2023}. The influence of forcing structure on dynamical responses is well recognized \cite{farrell1993}. Related developments in optimal experimental design \cite{hooker2015,iolov2017,huan2024}, covariance steering,
and stochastic control \cite{liu2024a,liu2024b,garg2024}
address information acquisition and terminal-state statistics. In contrast, we investigate how the directional allocation of a fixed diffusion budget modifies predictive information while keeping the deterministic dynamics, precursor ensemble,
and observation channel unchanged.

The central question addressed in this work is how stochastic forcing modifies predictive information across forecast horizons and how its directional structure governs this response. Within the framework of It\^o diffusion, we derive a symmetric predictive-information susceptibility matrix incorporating deterministic evolution, precursor-conditioned initial measures,
and observation curvature. Its extremal eigenvalues and associated eigenspaces determine the extremal information responses and optimal forcing covariances, respectively. Using an exactly solvable stochastic rotation model on a two-dimensional torus, we demonstrate that forcing along the first coordinate enhances predictive information and is uniquely optimal at short forecast horizons, whereas at a later horizon it suppresses information and forcing along the second coordinate becomes optimal.

The underlying physical mechanism is the differential attenuation of competing Fourier harmonics. Preferential damping of higher harmonics reduces destructive interference, thereby enhancing precursor discrimination despite the attenuation of individual modes. We derive an explicit harmonic-interference criterion governing information enhancement and suppression and establish
the persistence of response signs and optimal-direction ordering under event-entropy normalization for sufficiently small observation contrast. These results demonstrate that horizon-dependent information enhancement can emerge without chaotic dynamics, threshold-crossing resonance, or nonlinear dynamical coupling. Rather than creating information, stochastic forcing modifies its accessibility through a prescribed observation.
The susceptibility framework provides an analytical basis for extending directional forcing optimization to nonlinear dynamical systems under appropriate regularity conditions.

The remainder of the paper is organized as follows.
Section~\ref{s2} introduces the stochastic dynamics and
predictive-information framework. Section~\ref{s3} derives the susceptibility matrix and spectral optimization principle.Section~\ref{s4} presents the exactly solvable model. Section~\ref{s5} establishes horizon-dependent information responses and optimal forcing-direction switching. Section~\ref{s6} discusses the physical mechanism and limitations, and Sec.~\ref{s7} presents the conclusions. 
\section{\label{s2} Stochastic dynamics and predictive information}
We consider an $n$-dimensional stochastic dynamical system governed by the It\^{o} stochastic differential equation \cite{ito1951}
\begin{align}
d\mathbf{X}_t &= \mathbf{F}(\mathbf{X}_t)\,dt
+ \sqrt{2\varepsilon}\,\mathbf{B}\,d\mathbf{W}_t,
\nonumber\\
\mathbf{Q} &= \mathbf{B}\mathbf{B}^{\mathrm{T}} \succeq 0,
\qquad \operatorname{tr}\mathbf{Q} = 1.
\label{e1}
\end{align}
Here, $\mathbf{F}$ denotes the deterministic vector field, 
while the second term represents stochastic forcing through a standard multidimensional Wiener process $\mathbf{W}_t$. The constant matrix $\mathbf{B}$ specifies the noise amplitude, and $\varepsilon \geq 0$ controls the overall noise intensity. The symmetric positive semi-definite matrix $\mathbf{Q}$ characterizes the directional structure and relative strength of the stochastic forcing. The trace constraint $\operatorname{tr}\mathbf{Q}=1$ fixes the total instantaneous noise variance rate at $2\varepsilon$, allowing different forcing configurations to be compared at fixed noise intensity in non-dimensional coordinates. Throughout, the drift field $\mathbf{F}$ is assumed to satisfy appropriate regularity and growth conditions ensuring the existence of a unique, non-explosive strong solution.

The infinitesimal generator and the associated transition 
semigroup are defined as follows:
\begin{align}
\mathcal{L}_{\varepsilon,\mathbf{Q}}
&= \mathbf{F}\cdot\nabla
+ \varepsilon\mathcal{A}_{\mathbf{Q}},
\label{e2}\\
\mathcal{A}_{\mathbf{Q}}
&= \sum_{a,b=1}^{n} Q_{ab}\partial_a\partial_b,
\label{e3}\\
P_{\varepsilon,\mathbf{Q}}^{t}f(\mathbf{x})
&= \mathbb{E}_{\mathbf{x}}[f(\mathbf{X}_t)].
\label{e4}
\end{align}
Here, $\partial_a \equiv \partial/\partial x_a$. 
In the deterministic limit ($\varepsilon=0$), the transition semigroup reduces to $P_0^t f(\mathbf{x})=f(\boldsymbol{\phi}^{t}(\mathbf{x}))$, 
where $\boldsymbol{\phi}^{t}$ denotes the deterministic flow generated by the vector field $\mathbf{F}$.

Let $Z$ be a finite-valued precursor with probabilities 
$\pi_z>0$, satisfying $\sum_z\pi_z=1$, and associated 
conditional initial-state measures $\mu_z$, both independent of $\varepsilon$ and $\mathbf{Q}$. The driving Wiener process is assumed to be independent of both the initial state and the precursor. At a prescribed forecast horizon $t$, a binary observation $Y_t\in\{0,1\}$ is generated according to $\Pr(Y_t=1\mid\mathbf{X}_t,Z)=f(\mathbf{X}_t)$, where $f$ is a fixed, sufficiently smooth observation function satisfying $0<f<1$. The conditional and marginal event probabilities are then given by

\begin{align}
q_z(t;\varepsilon,\mathbf{Q})
&=\Pr(Y_t=1\mid Z=z)
\nonumber\\
&=\int P_{\varepsilon,\mathbf{Q}}^t f(\mathbf{x})
\,\mu_z(d\mathbf{x}),
\label{e5}\\
p(t;\varepsilon,\mathbf{Q})
&=\sum_z\pi_z q_z(t;\varepsilon,\mathbf{Q}).
\label{e6}
\end{align}

The predictive information carried by the precursor about 
the future binary observation is quantified by the Shannon 
mutual information~\cite{shannon1948},

\begin{align}
I(t;\varepsilon,\mathbf{Q})
&=I(Z;Y_t)
\nonumber\\
&=h(p)-\sum_z\pi_z h(q_z),
\label{e7}
\end{align}
where
\begin{align}
h(u)=-u\log u-(1-u)\log(1-u)
\label{e8}
\end{align}

is the binary entropy function. Natural logarithms are used throughout, and information is therefore measured in nats.

By keeping the precursor ensemble and the observation function fixed, this formulation isolates the influence of stochastic forcing on event-specific predictive information. Although the data-processing inequality imposes the upper bound $I(Z;Y_t)\leq I(Z;\mathbf{X}_0)$, it does not preclude an enhancement of predictive information relative to the corresponding deterministic observation channel. The objective of the present analysis is to characterize the dependence of predictive information on the forecast horizon $t$ and the 
noise covariance structure $\mathbf{Q}$ in the weak-noise 
regime.

\begin{figure*}[t]
\centering
\includegraphics[width=0.8\textwidth]{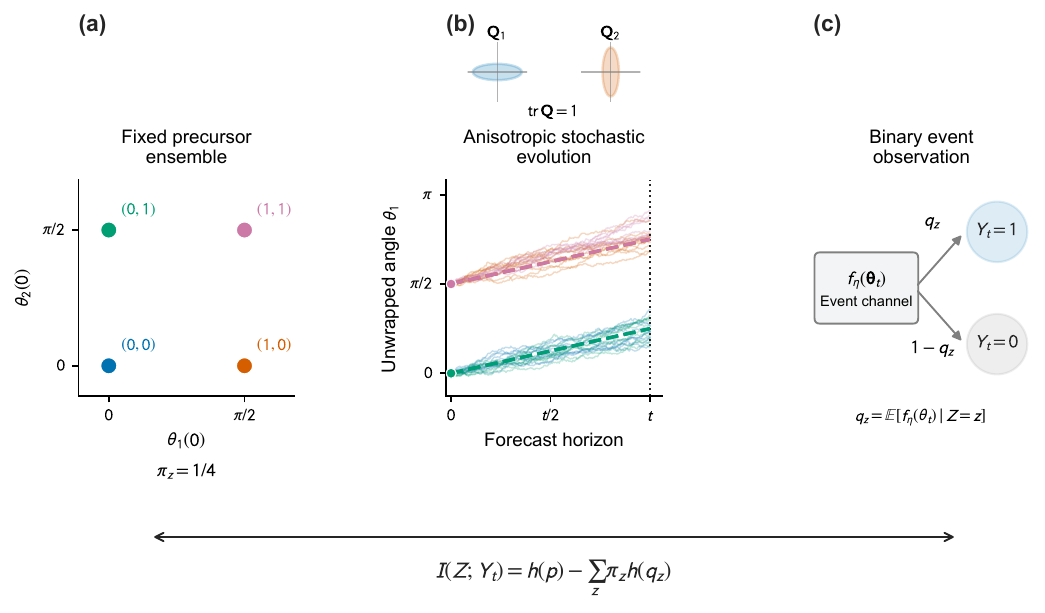}
\caption{ Physical setup for horizon-dependent predictive information. The precursor-conditioned initial ensembles are fixed as the diffusion covariance is varied.}
\label{fig1}
\end{figure*}

Fig~(\ref{fig1}) provides a schematic representation of 
the predictive information framework introduced above. 
The construction separates three fundamental components: 
the initial precursor ensemble, the stochastic evolution 
of the system, and the binary observation channel. By 
holding the precursor ensemble and the observation function fixed, variations in predictive information can be attributed to the interplay between deterministic evolution, noise intensity, noise covariance structure, and the forecast horizon. This formulation provides a systematic basis for investigating whether weak stochastic forcing enhances or suppresses event-specific predictive information relative to the deterministic limit.
\section{\label{s3} Predictive-information susceptibility and optimal forcing}
We characterize the response of the predictive mutual 
information defined in Eq.~(\ref{e7}) to weak stochastic 
forcing at a fixed forecast horizon $t>0$. Let
\begin{align}
q_z^{(0)}(t) &= q_z(t;0,\mathbf{Q}),
\label{e9}\\
p^{(0)}(t) &= \sum_z \pi_z q_z^{(0)}(t)
\label{e10}
\end{align}
denote the deterministic conditional and marginal event 
probabilities, respectively. Assuming $0<q_z^{(0)}<1$ 
and the existence of a well-defined first-order semigroup 
response to the diffusion operator, the conditional 
probability susceptibility can be expressed as
\begin{align}
\left.
\frac{\partial q_z}{\partial\varepsilon}
\right|_{0^+}
&= \sum_{a,b=1}^{n} Q_{ab}C_{z,ab}(t),
\nonumber\\
\mathbf{C}_z(t) &= \mathbf{C}_z^{\mathrm{T}}(t).
\label{e11}
\end{align}
Since the precursor weights are independent of the noise 
intensity, differentiation of Eq.~(\ref{e7}) with respect 
to $\varepsilon$ yields
\begin{align}
\frac{\partial I}{\partial\varepsilon}
= \sum_z \pi_z
\frac{\partial q_z}{\partial\varepsilon}
\left[h'(p)-h'(q_z)\right],
\label{e12}
\end{align}
where
\begin{align}
h'(u)=\log\left(\frac{1-u}{u}\right).
\label{e13}
\end{align}
Substituting Eq.~(\ref{e11}) into Eq.~(\ref{e12}), 
the first-order information response can be written in 
the compact form
\begin{align}
\left.
\frac{\partial I(t;\varepsilon,\mathbf{Q})}
{\partial\varepsilon}
\right|_{0^+}
=\operatorname{tr}
\left[\mathbf{Q}\mathbf{K}_I(t)\right],
\label{e14}
\end{align}
where the symmetric predictive-information susceptibility 
matrix $\mathbf{K}_I(t)$ is defined componentwise as
\begin{align}
[\mathbf{K}_I(t)]_{ab}
= \sum_z \pi_z C_{z,ab}(t)
\log\left[
\frac{q_z^{(0)}(1-p^{(0)})}
{p^{(0)}(1-q_z^{(0)})}
\right].
\label{e15}
\end{align}
Consequently, the weak-noise expansion of the predictive 
mutual information takes the form
\begin{align}
I(t;\varepsilon,\mathbf{Q})
&= I^{(0)}(t)
+\varepsilon\operatorname{tr}
\left[\mathbf{Q}\mathbf{K}_I(t)\right]
\nonumber\\
&\quad +o(\varepsilon).
\label{e16}
\end{align}
The logarithmic factor in Eq.~(\ref{e15}) weights the 
conditional probability response by the deterministic 
log-odds contrast between the precursor-conditioned and 
marginal event probabilities. A positive (negative) 
value of the susceptibility in Eq.~(\ref{e14}) therefore 
indicates enhancement (suppression) of predictive 
information to first order in the noise intensity.

Under suitable regularity conditions that permit semigroup
differentiation and integration with respect to the conditional initial-state measures $\mu_z$, the semigroup perturbation formula \cite{phillips1953} yields
\begin{align}
\left.
\frac{\partial P_{\varepsilon,\mathbf{Q}}^t f}
{\partial\varepsilon}
\right|_{0^+}
=
\int_0^t
P_0^\tau \mathcal{A}_{\mathbf{Q}}
P_0^{t-\tau}f\,d\tau.
\label{e17}
\end{align}
Using Eqs.~(\ref{e3}) and (\ref{e5}), the conditional 
probability susceptibility is consequently obtained as
\begin{align}
C_{z,ab}(t)
&= \int_0^t d\tau
\int \mu_z(d\mathbf{x})\,
\nonumber\\
&\quad \times
P_0^\tau
\left[
\partial_a\partial_b
\left(P_0^{t-\tau}f\right)
\right](\mathbf{x}).
\label{e18}
\end{align}
Here, $\tau$ denotes the elapsed time at which the 
diffusion perturbation acts, whereas $t-\tau$ represents 
the remaining deterministic propagation time. 
Eq.~(\ref{e18}) thus relates the weak-noise response 
to the accumulated curvature of the propagated event 
observable along deterministic trajectories. This 
representation relies on the stated regularity conditions 
and need not remain valid for discontinuous event 
indicators.

The optimal forcing covariance is obtained by maximizing 
the first-order information response in Eq.~(\ref{e14}) 
subject to the fixed-trace constraint in Eq.~(\ref{e1}). 
By the spectral variational principle \cite{fan1949},
\begin{align}
\max_{\substack{\mathbf{Q}\succeq 0\\
\operatorname{tr}\mathbf{Q}=1}}
\operatorname{tr}
\left[\mathbf{Q}\mathbf{K}_I(t)\right]
&=\lambda_{\max}\left[\mathbf{K}_I(t)\right],
\label{e19}\\
\min_{\substack{\mathbf{Q}\succeq 0\\
\operatorname{tr}\mathbf{Q}=1}}
\operatorname{tr}
\left[\mathbf{Q}\mathbf{K}_I(t)\right]
&=\lambda_{\min}\left[\mathbf{K}_I(t)\right].
\label{e20}
\end{align}
To establish these bounds, consider the spectral 
decomposition of the symmetric susceptibility matrix,
\begin{align}
\mathbf{K}_I(t)
=\sum_{j=1}^{n}
\lambda_j(t)\mathbf{v}_j(t)
\mathbf{v}_j^{\mathrm{T}}(t),
\label{e21}
\end{align}
where the eigenvectors $\{\mathbf{v}_j(t)\}_{j=1}^{n}$ 
form an orthonormal basis. Substituting 
Eq.~(\ref{e21}) into the trace expression gives
\begin{align}
\operatorname{tr}
\left[\mathbf{Q}\mathbf{K}_I(t)\right]
&=\sum_{j=1}^{n}\lambda_j(t)w_j,
\label{e22}\\
w_j &= \mathbf{v}_j^{\mathrm{T}}(t)
\mathbf{Q}\mathbf{v}_j(t).
\label{e23}
\end{align}
Since $\mathbf{Q}\succeq 0$ and 
$\operatorname{tr}\mathbf{Q}=1$, the weights satisfy
\begin{align}
w_j\geq 0,\qquad
\sum_{j=1}^{n}w_j=1.
\label{e24}
\end{align}
The first-order information susceptibility is therefore 
a convex combination of the eigenvalues of 
$\mathbf{K}_I(t)$, implying
\begin{align}
\lambda_{\min}\left[\mathbf{K}_I(t)\right]
&\leq
\operatorname{tr}
\left[\mathbf{Q}\mathbf{K}_I(t)\right]
\nonumber\\
&\leq
\lambda_{\max}\left[\mathbf{K}_I(t)\right].
\label{e25}
\end{align}
The upper and lower bounds are attained by the rank-one 
covariance matrices
\begin{align}
\mathbf{Q}_{\max}(t)
&=\mathbf{v}_{\max}(t)
\mathbf{v}_{\max}^{\mathrm{T}}(t),
\label{e26}\\
\mathbf{Q}_{\min}(t)
&=\mathbf{v}_{\min}(t)
\mathbf{v}_{\min}^{\mathrm{T}}(t),
\label{e27}
\end{align}
respectively, where $\mathbf{v}_{\max}(t)$ and 
$\mathbf{v}_{\min}(t)$ are normalized eigenvectors 
associated with the largest and smallest eigenvalues 
of $\mathbf{K}_I(t)$. The maximizing covariance is 
unique when the largest eigenvalue is simple.

A strictly positive first-order information response 
is attainable if and only if
\begin{align}
\lambda_{\max}\left[\mathbf{K}_I(t)\right]>0.
\label{e28}
\end{align}
When the spectrum of $\mathbf{K}_I(t)$ contains both 
positive and negative eigenvalues, weak stochastic 
forcing can either enhance or suppress predictive 
information, depending on the orientation of the 
forcing covariance. Since $\mathbf{K}_I(t)$ depends 
explicitly on the forecast horizon, both the sign of 
the information response along a fixed forcing direction 
and the optimal forcing direction may vary with $t$. 
The following sections demonstrate these effects within 
an exactly solvable two-dimensional stochastic dynamical 
model.
\section{\label{s4} Exactly solvable two-dimensional model}
To demonstrate the horizon-dependent response of predictive 
information and elucidate its underlying physical mechanism, 
we consider an exactly solvable stochastic dynamical system 
consisting of two angular degrees of freedom evolving on 
the torus $\mathbb{T}^{2}$. The governing dynamics are
\begin{align}
d\boldsymbol{\theta}_t
&= \boldsymbol{\omega}\,dt
+\sqrt{2\varepsilon}\,\mathbf{B}\,d\mathbf{W}_t
\quad (\mathrm{mod}\;2\pi),
\label{e29}\\
\boldsymbol{\omega}
&=(4,1)^{\mathrm{T}},
\qquad
\mathbf{B}\mathbf{B}^{\mathrm{T}}=\mathbf{Q}.
\label{e30}
\end{align}
The unequal angular velocities introduce distinct 
deterministic time scales, allowing the two angular degrees 
of freedom to contribute differently to predictive information 
as the forecast horizon varies. The precursor 
$\mathbf{Z}=(Z_1,Z_2)$ is uniformly distributed over 
$\{0,1\}^{2}$ and determines the initial angular configuration 
according to
\begin{align}
\theta_j(0)=\frac{\pi Z_j}{2},
\qquad j=1,2.
\label{e31}
\end{align}

To introduce competing contributions to the observation 
channel, we define the harmonic function
\begin{align}
g(\theta)
&=\frac{1}{5}\cos\theta
-\frac{2}{25}\cos(2\theta),
\label{e32}\\
s_1&=1,\qquad s_2=\frac{1}{2}.
\label{e33}
\end{align}
The presence of competing Fourier harmonics permits partial 
cancellation of precursor-conditioned signals during 
deterministic evolution. Since diffusion attenuates distinct 
Fourier modes at different rates, stochastic forcing can 
modify this cancellation and thereby enhance the 
distinguishability of precursor-conditioned event 
probabilities. This competition provides the physical 
mechanism underlying noise-enhanced predictive information 
in the present model.

The binary event is generated through the smooth 
observation channel
\begin{align}
\Pr(Y_t=1\mid\boldsymbol{\theta}_t)
&=f_{\eta}(\boldsymbol{\theta}_t)
\nonumber\\
&=\frac{1}{2}
+\eta\sum_{j=1}^{2}s_jg(\theta_j(t)),
\label{e34}
\end{align}
where $0<\eta\leq 1$. The parameter $\eta$ controls the 
contrast of the observation channel independently of the 
dynamical noise intensity $\varepsilon$. Thus, the 
observation contrast and stochastic forcing constitute 
two distinct control parameters. Since 
$|g(\theta)|\leq 7/25$, the observation function satisfies
\begin{align}
\frac{2}{25}
\leq f_{\eta}(\boldsymbol{\theta})
\leq \frac{23}{25},
\label{e35}
\end{align}
ensuring that the event probabilities remain strictly 
within the interval $(0,1)$.

The constant-drift dynamics in Eq.~(\ref{e29}) allow 
the conditional Fourier modes to be evaluated exactly. 
Using the characteristic function of the Gaussian noise 
displacement, we obtain, for any integer $k$,
\begin{align}
\mathbb{E}\left[
e^{ik\theta_j(t)}\mid\theta_j(0)
\right]
&=e^{ik[\theta_j(0)+\omega_jt]}
\nonumber\\
&\quad\times e^{-k^{2}\varepsilon Q_{jj}t}.
\label{e36}
\end{align}
Eq.~(\ref{e36}) explicitly separates the effects of 
deterministic rotation and stochastic diffusion. While 
the deterministic dynamics produce a phase shift, 
diffusion induces an exponential attenuation of the 
Fourier amplitudes at a rate proportional to the square 
of the harmonic index. Consequently, the second harmonic 
decays four times faster than the first harmonic. This 
differential attenuation is central to the redistribution 
of precursor-conditioned signals under stochastic forcing.

Introducing the effective marginal diffusion coefficient 
$D=\varepsilon Q_{jj}$, we define
\begin{align}
u_j(z,t,D)
&=\frac{1}{5}e^{-Dt}
\cos\left(\frac{\pi z}{2}+\omega_jt\right)
\nonumber\\
&\quad-\frac{2}{25}e^{-4Dt}
\cos(\pi z+2\omega_jt).
\label{e37}
\end{align}
The exact conditional event probabilities are then given by
\begin{align}
q_{z_1z_2}(t;\varepsilon,\mathbf{Q})
&=\frac{1}{2}
+\eta\sum_{j=1}^{2}s_j
u_j(z_j,t,\varepsilon Q_{jj}).
\label{e38}
\end{align}

Although the off-diagonal elements of $\mathbf{Q}$ 
introduce correlations between the stochastic angular 
displacements, they do not contribute to the expectation 
of the additive observation function in 
Eq.~(\ref{e34}). Furthermore, deterministic rotation 
preserves the additive structure of the propagated 
observable, causing the mixed derivatives in 
Eq.~(\ref{e18}) to vanish. Consequently, predictive 
information depends exclusively on the diagonal elements 
of $\mathbf{Q}$, even at finite noise intensity. This 
property follows from the separable structure of the 
observation channel rather than from an assumption of 
statistical independence between the angular noise 
displacements.

To characterize the weak-noise information response, 
we introduce the deterministic baseline signals
\begin{align}
U_{\mathbf{z}}(t)
&=\sum_{j=1}^{2}s_j
g\left(\frac{\pi z_j}{2}+\omega_jt\right),
\label{e39}\\
\overline{U}(t)
&=\frac{1}{4}
\sum_{\mathbf{z}\in\{0,1\}^{2}}
U_{\mathbf{z}}(t).
\label{e40}
\end{align}
These quantities characterize the precursor-conditioned 
and ensemble-averaged observation signals in the absence 
of stochastic forcing, respectively.

The corresponding first-order diffusion derivatives 
are obtained by differentiating Eq.~(\ref{e37}) with 
respect to $D$,
\begin{align}
v_j(z,t)
&=\left.
\frac{\partial u_j(z,t,D)}{\partial D}
\right|_{D=0^{+}}
\nonumber\\
&=-t\left[
\frac{1}{5}
\cos\left(\frac{\pi z}{2}+\omega_jt\right)
\right.
\nonumber\\
&\qquad\left.
-\frac{8}{25}\cos(\pi z+2\omega_jt)
\right].
\label{e41}
\end{align}
Equivalently, the diffusion derivative can be expressed 
in terms of the local curvature of the harmonic function,
\begin{align}
v_j(z,t)
=t\,g''\left(\frac{\pi z}{2}+\omega_jt\right),
\label{e42}
\end{align}
in agreement with the general deterministic curvature 
representation established in Eq.~(\ref{e18}). 
Eq.~(\ref{e42}) reveals that the first-order 
response of the observation signal is governed by the 
curvature of the harmonic function evaluated at the 
deterministically evolved angular configuration. Since 
this curvature varies with the forecast horizon, 
diffusion can either increase or decrease individual 
precursor-conditioned event probabilities.

The deterministic conditional and marginal event 
probabilities are respectively given by
\begin{align}
q_{\mathbf{z}}^{(0)}(t)
&=\frac{1}{2}+\eta U_{\mathbf{z}}(t),
\label{e43}\\
p^{(0)}(t)
&=\frac{1}{2}+\eta\overline{U}(t).
\label{e44}
\end{align}
Differentiating Eq.~(\ref{e38}) with respect to the 
noise intensity yields
\begin{align}
\left.
\frac{\partial q_{\mathbf{z}}}
{\partial\varepsilon}
\right|_{0^{+}}
=\eta\sum_{j=1}^{2}
s_jQ_{jj}v_j(z_j,t).
\label{e45}
\end{align}
Substitution into the general information susceptibility 
defined in Eq.~(\ref{e15}) gives the exact directional 
susceptibility coefficients
\begin{align}
R_j(t;\eta)
&=\frac{\eta s_j}{4}
\sum_{\mathbf{z}\in\{0,1\}^{2}}
v_j(z_j,t)
\nonumber\\
&\quad\times
\log\left[
\frac{
q_{\mathbf{z}}^{(0)}(1-p^{(0)})
}{
p^{(0)}(1-q_{\mathbf{z}}^{(0)})
}
\right].
\label{e46}
\end{align}
The coefficients $R_j(t;\eta)$ quantify the sensitivity 
of predictive information to weak stochastic forcing 
along the respective angular directions. Their values 
are determined jointly by the diffusion-induced 
modification of the conditional observation signals 
and the deterministic log-odds contrast between the 
precursor-conditioned and marginal event probabilities. 
Thus, the sign of the information response is not 
determined by diffusion alone, but by its interplay 
with the deterministic evolution and the structure of 
the observation channel.

Owing to the additive structure of the observation 
function, the predictive-information susceptibility 
matrix is diagonal,
\begin{align}
\mathbf{K}_I(t;\eta)
=\begin{pmatrix}
R_1(t;\eta) & 0\\
0 & R_2(t;\eta)
\end{pmatrix}.
\label{e47}
\end{align}
The first-order information response consequently 
reduces to
\begin{align}
\left.
\frac{\partial I(t;\varepsilon,\mathbf{Q})}
{\partial\varepsilon}
\right|_{0^{+}}
&=Q_{11}R_1(t;\eta)
\nonumber\\
&\quad+Q_{22}R_2(t;\eta).
\label{e48}
\end{align}
Eq.~(\ref{e48}) demonstrates that the weak-noise 
information response is determined by the distribution 
of the available noise intensity between the two 
angular directions.

Eq.~(\ref{e37}) and (\ref{e38}) remain valid at 
arbitrary noise intensity, whereas 
Eqs.~(\ref{e41})--(\ref{e48}) characterize the exact 
zero-noise susceptibility without invoking any 
small-$\eta$ approximation. Under the fixed-trace 
constraint $\operatorname{tr}\mathbf{Q}=1$, the 
maximum and minimum attainable susceptibilities are
\begin{align}
\lambda_{\max}[\mathbf{K}_I(t;\eta)]
&=\max\{R_1(t;\eta),R_2(t;\eta)\},
\label{e49}\\
\lambda_{\min}[\mathbf{K}_I(t;\eta)]
&=\min\{R_1(t;\eta),R_2(t;\eta)\}.
\label{e50}
\end{align}
The optimal forcing direction is therefore determined 
by the relative magnitudes of the two directional 
susceptibility coefficients. Physically, concentrating 
the stochastic forcing along the direction associated 
with the larger susceptibility maximizes the first-order 
predictive-information response at the prescribed 
forecast horizon.

Because the two angular degrees of freedom evolve on 
distinct deterministic time scales, their contributions 
to predictive information need not retain the same sign 
or relative ordering as the forecast horizon varies. 
The following section establishes analytically that 
both the signs and the ordering of the directional 
susceptibility coefficients can change with the forecast 
horizon, giving rise to horizon-dependent information 
enhancement, suppression, and switching of the optimal 
forcing direction.

\section{\label{s5} Horizon-selective enhancement and switching}
To establish the horizon dependence of the predictive 
information response and identify the physical mechanism 
responsible for its sign reversal, we introduce the 
precursor contrast
\begin{align}
\Delta_j(t,D)=u_j(0,t,D)-u_j(1,t,D),
\label{e51}
\end{align}
associated with the conditional observation signal in 
Eq.~(\ref{e37}). This quantity measures the separation 
between the observation signals generated by the two 
possible precursor states along the $j$th angular 
direction. Its deterministic value and zero-diffusion 
derivative are defined, respectively, as
\begin{align}
d_j(t)&=\Delta_j(t,0),
\label{e52}\\
e_j(t)&=\left.
\frac{\partial\Delta_j(t,D)}{\partial D}
\right|_{D=0^{+}}.
\label{e53}
\end{align}
Using Eq.~(\ref{e37}), these quantities can be evaluated 
explicitly as
\begin{align}
d_j(t)
&=\frac{1}{5}
\left[\cos(\omega_jt)+\sin(\omega_jt)\right]
\nonumber\\
&\quad-\frac{4}{25}\cos(2\omega_jt),
\label{e54}\\
e_j(t)
&=-t\left\{
\frac{1}{5}
\left[\cos(\omega_jt)+\sin(\omega_jt)\right]
\right.
\nonumber\\
&\qquad\left.
-\frac{16}{25}\cos(2\omega_jt)
\right\}.
\label{e55}
\end{align}
While $d_j(t)$ characterizes the deterministic 
distinguishability of the precursor-conditioned signals, 
$e_j(t)$ quantifies the extent to which weak diffusion 
modifies this distinguishability. The interplay between 
these two quantities determines whether stochastic 
forcing enhances or suppresses predictive information.

To obtain an analytical characterization of this 
mechanism, we consider the regime of weak observation 
contrast, $\eta\ll 1$. Expanding the log-odds function 
about the unbiased event probability gives
\begin{align}
\log\left(\frac{1/2+x}{1/2-x}\right)
=4x+O(x^3).
\label{e56}
\end{align}
Application of this expansion to the exact susceptibility 
coefficients in Eq.~(\ref{e46}) yields
\begin{align}
R_j(t;\eta)
&=4\eta^2s_j
\operatorname{Cov}_{\mathbf{Z}}
(v_j,U_{\mathbf{Z}})
\nonumber\\
&\quad+O(\eta^4t).
\label{e57}
\end{align}
The remainder follows from the uniform boundedness of 
$U_{\mathbf{Z}}$ and the scaling $v_j=O(t)$. Defining
\begin{align}
G_j=g\left(\frac{\pi Z_j}{2}+\omega_jt\right),
\label{e58}
\end{align}
and using the statistical independence of the precursor 
components, we obtain
\begin{align}
\operatorname{Cov}_{\mathbf{Z}}
(v_j,U_{\mathbf{Z}})
=s_j\operatorname{Cov}_{\mathbf{Z}}(v_j,G_j).
\label{e59}
\end{align}
For an equiprobable binary precursor, the covariance 
on the right-hand side reduces to
\begin{align}
\operatorname{Cov}_{\mathbf{Z}}(v_j,G_j)
=\frac{d_j(t)e_j(t)}{4}.
\label{e60}
\end{align}
Consequently, the directional information susceptibility 
takes the asymptotic form
\begin{align}
R_j(t;\eta)
=\eta^2s_j^2d_j(t)e_j(t)
+O(\eta^4t).
\label{e61}
\end{align}
The estimate holds uniformly for $t\geq 0$, with the 
indicated factor $t$ in the remainder as $\eta\to 0$.

Eq.~(\ref{e61}) establishes a direct connection 
between the weak-noise information response and the 
diffusion-induced modification of precursor 
distinguishability. In particular, since
\begin{align}
\left.
\frac{\partial\Delta_j^2(t,D)}{\partial D}
\right|_{D=0^{+}}
=2d_j(t)e_j(t),
\label{e62}
\end{align}
the leading-order information susceptibility is governed 
by the rate of change of the squared precursor contrast 
under weak diffusion. A positive value of $d_je_j$ 
therefore indicates that diffusion increases the 
separation between the precursor-conditioned observation 
signals, whereas a negative value corresponds to a 
reduction in their distinguishability.

The physical origin of this behavior becomes particularly 
transparent by expressing the precursor contrast as a 
superposition of two competing Fourier contributions,
\begin{align}
\Delta_j(t,D)
=A_j(t)e^{-Dt}+B_j(t)e^{-4Dt},
\label{e63}
\end{align}
where
\begin{align}
A_j(t)
&=\frac{\cos(\omega_jt)+\sin(\omega_jt)}{5},
\label{e64}\\
B_j(t)
&=-\frac{4}{25}\cos(2\omega_jt).
\label{e65}
\end{align}
It follows that
\begin{align}
d_j(t)e_j(t)
=-t(A_j+B_j)(A_j+4B_j).
\label{e66}
\end{align}
For $t>0$ and $A_j\neq 0$, the leading-order 
susceptibility is strictly positive if and only if
\begin{align}
-1<\frac{B_j}{A_j}<-\frac{1}{4}.
\label{e67}
\end{align}
This condition identifies the regime in which differential 
harmonic attenuation produces an enhancement of precursor 
discrimination. Although diffusion suppresses the 
amplitudes of both Fourier modes, the more rapid 
attenuation of the second harmonic can weaken the 
destructive cancellation between the two contributions. 
The resulting precursor contrast can therefore increase 
even though neither individual harmonic is amplified.

Thus, noise-induced information enhancement in the 
present model originates from the selective attenuation 
of competing observation modes rather than from an 
amplification of the underlying dynamical signals. 
At the boundaries of the interval in Eq.~(\ref{e67}), 
the leading-order susceptibility vanishes, and the 
sign of the response must be determined from 
higher-order contributions in $\eta$.

\subsection{Short-horizon information enhancement}

We first examine the information response at short 
positive forecast horizons. Expanding 
Eqs.~(\ref{e54}) and (\ref{e55}) about $t=0$ gives
\begin{align}
d_j(t)&=\frac{1}{25}+O(t),
\label{e68}\\
e_j(t)&=\frac{11}{25}t+O(t^2).
\label{e69}
\end{align}
The positive leading-order values of both quantities 
indicate that weak diffusion initially increases the 
precursor contrast along both angular directions.

Using the observation weights specified in 
Eq.~(\ref{e33}), the directional susceptibilities 
in Eq.~(\ref{e61}) become
\begin{align}
R_1(t;\eta)
&=\frac{11}{625}\eta^2t
+O(\eta^2t^2)
\nonumber\\
&\quad+O(\eta^4t),
\label{e70}\\
R_2(t;\eta)
&=\frac{11}{2500}\eta^2t
+O(\eta^2t^2)
\nonumber\\
&\quad+O(\eta^4t).
\label{e71}
\end{align}
The strict leading-order inequalities imply that, 
for a sufficiently small fixed horizon $t_1>0$ 
and all sufficiently small $\eta>0$,
\begin{align}
R_1(t_1;\eta)>R_2(t_1;\eta)>0.
\label{e72}
\end{align}
Hence, weak stochastic forcing along either angular 
direction enhances predictive information at short 
forecast horizons. However, the enhancement is stronger 
along the first coordinate owing to its larger 
observation weight.

According to the spectral optimization principle 
established in Eqs.~(\ref{e19}) and (\ref{e20}), 
the unique optimal forcing covariance is
\begin{align}
\mathbf{Q}^{*}(t_1)
=\begin{pmatrix}
1&0\\
0&0
\end{pmatrix}.
\label{e73}
\end{align}
Thus, at sufficiently short horizons, the maximum 
first-order information enhancement is achieved by 
concentrating the entire available noise intensity 
along the first angular direction.

\subsection{Information reversal and switching of the 
optimal forcing direction}

The short-horizon ordering of the directional 
susceptibilities need not persist during subsequent 
deterministic evolution. To demonstrate this explicitly, 
we consider the later forecast horizon
\begin{align}
t_2=\frac{\pi}{16}.
\label{e74}
\end{align}
At this horizon, the faster angular coordinate satisfies 
$\omega_1t_2=\pi/4$, so that its second-harmonic 
contribution to the precursor contrast vanishes. 
Eqs.~(\ref{e54}) and (\ref{e55}) then yield
\begin{align}
d_1(t_2)&=\frac{\sqrt{2}}{5},
\label{e75}\\
e_1(t_2)&=-\frac{\sqrt{2}}{5}t_2,
\label{e76}
\end{align}
and consequently
\begin{align}
d_1(t_2)e_1(t_2)
=-\frac{2t_2}{25}<0.
\label{e77}
\end{align}
The disappearance of the competing second-harmonic 
contribution eliminates the cancellation mechanism 
responsible for noise-enhanced precursor discrimination. 
At this horizon, diffusion simply attenuates the 
remaining first-harmonic contrast, thereby suppressing 
predictive information to leading order in $\eta$.

For the slower angular coordinate, we introduce
\begin{align}
A&=\cos\left(\frac{\pi}{16}\right)
+\sin\left(\frac{\pi}{16}\right),
\label{e78}\\
C&=\cos\left(\frac{\pi}{8}\right).
\label{e79}
\end{align}
The deterministic precursor contrast and its diffusion 
derivative are then given by
\begin{align}
d_2(t_2)
&=\frac{A}{5}-\frac{4C}{25}>0,
\label{e80}\\
e_2(t_2)
&=t_2\left(\frac{16C}{25}-\frac{A}{5}\right)>0.
\label{e81}
\end{align}
These inequalities follow directly from
\begin{align}
1<A\leq\sqrt{2},
\qquad
\frac{\sqrt{2}}{2}<C<1.
\label{e82}
\end{align}
Unlike the faster coordinate, the slower angular 
coordinate retains competing harmonic contributions 
at the selected horizon. The differential attenuation 
of these contributions continues to enhance the 
precursor contrast under weak diffusion.

Eq.~(\ref{e61}) therefore implies that, for all 
sufficiently small $\eta>0$,
\begin{align}
R_1(t_2;\eta)<0<R_2(t_2;\eta).
\label{e83}
\end{align}
The unique optimal forcing covariance consequently 
becomes
\begin{align}
\mathbf{Q}^{*}(t_2)
=\begin{pmatrix}
0&0\\
0&1
\end{pmatrix}.
\label{e84}
\end{align}
Eqs.~(\ref{e73}) and (\ref{e84}) demonstrate that 
the optimal distribution of stochastic forcing changes 
with the forecast horizon, even though the governing 
dynamics, precursor ensemble, observation function, 
and total noise intensity remain unchanged.

Choosing a common sufficiently small observation 
contrast $\eta$ for both horizons establishes two 
distinct effects: a reversal of the information 
response under forcing along the first angular 
direction, and a switch of the unique optimal 
forcing covariance from the first to the second 
angular direction.

By continuity of the exact susceptibility coefficients, 
there exists at least one intermediate switching 
horizon $t_{\mathrm{sw}}\in(t_1,t_2)$ satisfying
\begin{align}
R_1(t_{\mathrm{sw}};\eta)
=R_2(t_{\mathrm{sw}};\eta),
\label{e85}
\end{align}
and at least one information-reversal horizon 
$t_{\mathrm{rev}}\in(t_1,t_2)$ satisfying
\begin{align}
R_1(t_{\mathrm{rev}};\eta)=0.
\label{e86}
\end{align}
At the switching horizon, the susceptibility matrix 
becomes proportional to the identity,
\begin{align}
\mathbf{K}_I(t_{\mathrm{sw}};\eta)
=R_1(t_{\mathrm{sw}};\eta)\mathbf{I}_2,
\label{e87}
\end{align}
where $\mathbf{I}_2$ denotes the two-dimensional 
identity matrix. Consequently, all admissible forcing 
covariances produce the same first-order information 
response at this horizon.

Physically, the switching horizon corresponds to a 
degeneracy of the directional information sensitivities, 
whereas the reversal horizon marks the transition 
between information enhancement and suppression under 
first-coordinate forcing. Neither the uniqueness nor 
the relative ordering of these horizons is required 
for the existence of the two effects established here.

The analytical results are illustrated at finite 
observation contrast in Table~\ref{tab1}, which reports 
the exact susceptibility coefficients obtained from 
Eq.~(\ref{e46}) for $\eta=0.1$.

\begin{table}[t]
\caption{Exact directional predictive-information 
susceptibilities obtained from Eq.~(\ref{e46}) for 
an observation contrast $\eta=0.1$. The two selected 
forecast horizons illustrate the reversal of the 
first-coordinate information response and the 
switching of the optimal forcing direction.}
\label{tab1}
\begin{ruledtabular}
\setlength{\tabcolsep}{3pt}
\begin{tabular}{ccc}
Horizon $t$ & $R_1(t;\eta)$ & $R_2(t;\eta)$ \\
\hline
$0.01$ 
& $2.08122118\times10^{-6}$ 
& $4.60337374\times10^{-7}$ \\
$\pi/16$ 
& $-1.57134256\times10^{-4}$ 
& $1.52732299\times10^{-5}$ \\
\end{tabular}
\end{ruledtabular}
\end{table}

\begin{figure*}[t]
\centering
\includegraphics[width=0.8\textwidth]{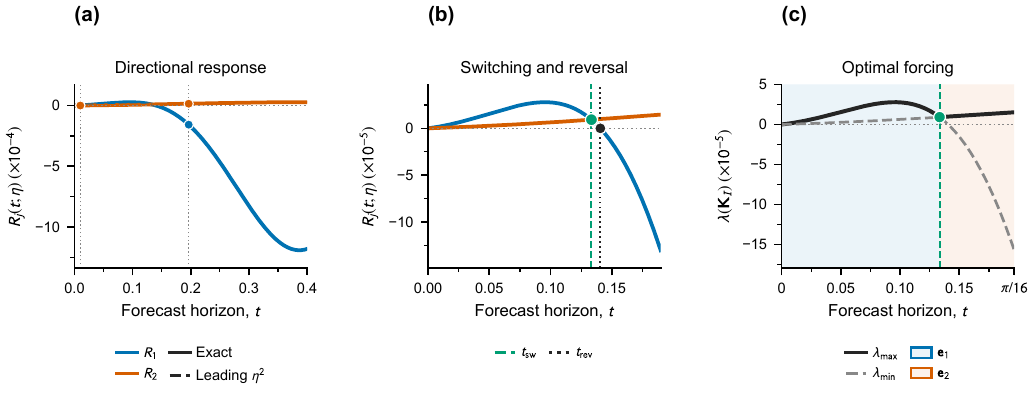}
\caption{
Horizon-dependent predictive-information response for 
$\eta=0.1$, $\omega_1=4$, and $\omega_2=1$.
(a) Exact (solid lines) and leading-order (dashed lines) 
directional susceptibilities.
(b) Switching and sign-reversal horizons.
(c) Extremal eigenvalues of $\mathbf{K}_I$, with shaded 
regions indicating the optimal forcing directions.
}
\label{fig2}
\end{figure*}

\begin{figure*}[t]
\centering
\includegraphics[width=0.85\textwidth]{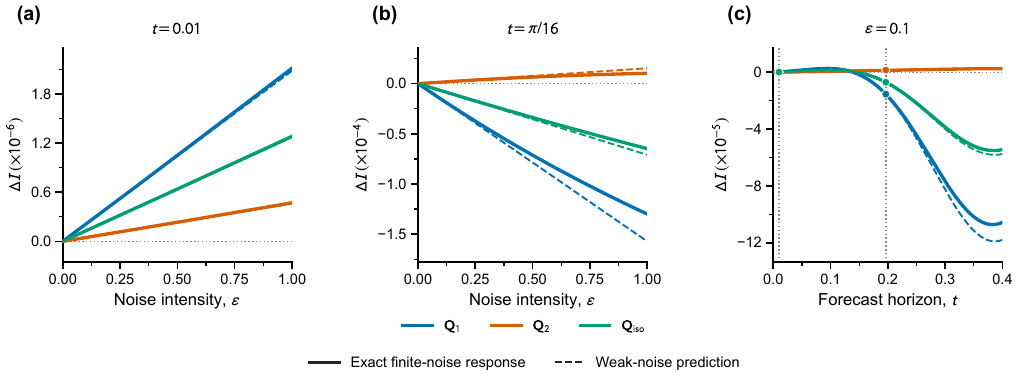}
\caption{
Finite-noise information response for $\eta=0.1$.
(a) Short horizon $t=0.01$.
(b) Later horizon $t=\pi/16$.
(c) Horizon-dependent response at $\varepsilon=0.1$.
Solid and dashed lines represent exact results and 
weak-noise predictions, respectively.
}
\label{fig3}
\end{figure*}

The exact finite-sum evaluations confirm that the 
sign reversal and directional switching predicted 
by the small-$\eta$ analysis persist at the finite 
observation contrast considered here. 
Fig.~(\ref{fig2}) resolves the horizon dependence 
of the exact directional susceptibilities, while 
Fig.~(\ref{fig3}) compares the finite-noise changes 
in predictive information with their corresponding 
zero-noise tangent predictions. These comparisons 
connect the analytical susceptibility framework to 
the behavior of the full finite-noise observation 
channel.
\subsection{Normalization by event entropy}

To account for changes in the marginal uncertainty of the
target event under stochastic forcing, we introduce the
normalized predictive information, which corresponds to
an asymmetric uncertainty coefficient \cite{theil1970},
\begin{align}
E(t;\varepsilon,\mathbf{Q})
=\frac{I(t;\varepsilon,\mathbf{Q})}
{h[p(t;\varepsilon,\mathbf{Q})]}.
\label{e88}
\end{align}
This quantity measures the fraction of event uncertainty 
resolved by knowledge of the precursor. Denoting the 
deterministic mutual information by 
$I^{(0)}=I(t;0,\mathbf{Q})$ and introducing the 
marginal probability susceptibility matrix
\begin{align}
\mathbf{M}(t)
=\sum_{\mathbf{z}}\pi_{\mathbf{z}}
\mathbf{C}_{\mathbf{z}}(t),
\label{e89}
\end{align}
the first-order response of the normalized predictive 
information follows from the quotient rule as
\begin{align}
\left.
\frac{\partial E}{\partial\varepsilon}
\right|_{0^+}
=\operatorname{tr}(\mathbf{Q}\mathbf{K}_E),
\label{e90}
\end{align}
where
\begin{align}
\mathbf{K}_E
=\frac{\mathbf{K}_I}{h(p^{(0)})}
-\frac{I^{(0)}h'(p^{(0)})}
{[h(p^{(0)})]^2}\mathbf{M}.
\label{e91}
\end{align}
The spectral optimization principle established in 
Sec.~III therefore also applies to the normalized 
information response.

In the weak-observation-contrast regime, the quantities 
entering Eq.~(\ref{e91}) satisfy
\begin{align}
h(p^{(0)})&=\ln 2+O(\eta^2),\nonumber\\
I^{(0)}&=O(\eta^2),\nonumber\\
h'(p^{(0)})&=O(\eta),\nonumber\\
\mathbf{M}(t)&=O(\eta t).
\label{e92}
\end{align}
Consequently, the normalized information response 
reduces to
\begin{align}
\left.
\frac{\partial E}{\partial\varepsilon}
\right|_{0^+}
=\frac{\operatorname{tr}
[\mathbf{Q}\mathbf{K}_I(t;\eta)]}{\ln 2}
+O(\eta^4t),
\label{e93}
\end{align}
where the remainder is uniform over all admissible 
diffusion covariances.

The strict susceptibility signs and directional ordering 
established at the two selected forecast horizons 
therefore persist under entropy normalization for 
sufficiently small $\eta$. Physically, this demonstrates 
that horizon-dependent information enhancement and 
switching of the optimal forcing direction are not 
eliminated by accounting for changes in the marginal 
event uncertainty. We emphasize, however, that entropy 
normalization quantifies the fraction of event uncertainty 
resolved by the precursor without constraining the 
marginal event probability to remain fixed.

\section{\label{s6}Physical mechanism and discussion}
The present results demonstrate that stochastic forcing 
need not uniformly degrade event-specific predictive 
information. Its influence is governed by the interplay 
between deterministic evolution, the covariance structure 
of the perturbation, the forecast horizon, and the 
observation channel. The predictive-information 
susceptibility matrix introduced in Sec.~\ref{s3} provides 
a unified characterization of these dependencies in the 
weak-noise regime. Its eigenvalues determine the attainable first-order information responses under a fixed diffusion budget, while the associated eigenspaces identify the optimal forcing directions. The horizon dependence of this spectral structure allows the same stochastic perturbation to enhance predictive information at one horizon and suppress it at another.

\begin{figure*}[t]
\centering
\includegraphics[width=0.85\textwidth]{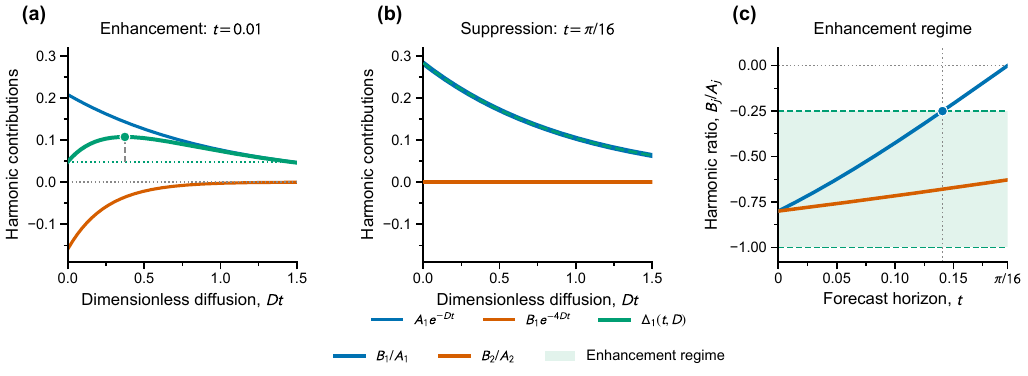}
\caption{
Physical mechanism of noise-induced information enhancement.
(a) Differential harmonic attenuation at $t=0.01$.
(b) Contrast suppression at $t=\pi/16$.
(c) Horizon-dependent harmonic ratios, with the shaded 
region indicating positive leading-order information 
susceptibility.
}
\label{fig4}
\end{figure*}

The exactly solvable model introduced in Sec.~\ref{s4} reveals 
the physical mechanism underlying this behavior through 
the differential attenuation of competing Fourier 
harmonics. The precursor contrast associated with the 
$j$th angular coordinate is given by
\begin{align}
\Delta_j(t,D)
=A_j(t)e^{-Dt}+B_j(t)e^{-4Dt},
\label{e94}
\end{align}
where $D=\varepsilon Q_{jj}$ denotes the effective 
marginal diffusion coefficient. Although diffusion 
attenuates both Fourier contributions, their unequal 
decay rates can increase the resultant contrast when 
the deterministic contributions partially cancel, 
as illustrated in Fig.~\ref{fig4}(a). In contrast, 
the absence of harmonic cancellation leads to 
monotonic contrast suppression [Fig.~\ref{fig4}(b)]. 
In the weak-observation-contrast regime, the condition
\begin{align}
-1<\frac{B_j(t)}{A_j(t)}<-\frac{1}{4},
\label{e95}
\end{align}
for $t>0$ and $A_j(t)\neq 0$, identifies the regime 
of positive leading-order information susceptibility, 
as illustrated in Fig.~\ref{fig4}(c). Noise-induced 
information enhancement thus originates from the 
reduction of destructive harmonic interference rather 
than the amplification of individual Fourier modes. 
In this sense, diffusion acts as a selective spectral 
filter that modifies the distinguishability of 
precursor-conditioned observation signals.

The unequal angular velocities introduce distinct 
deterministic time scales, placing the two coordinates 
in different harmonic-interference regimes as the 
forecast horizon varies. At sufficiently short positive 
horizons, weak stochastic forcing along either coordinate 
enhances predictive information, with the first coordinate 
exhibiting the larger susceptibility. At the later horizon 
$t=\pi/16$, the second-harmonic contribution to the 
first-coordinate precursor contrast vanishes, eliminating 
the cancellation mechanism responsible for its initial 
enhancement. Diffusion consequently suppresses the 
first-coordinate contrast, while the slower coordinate 
remains in the enhancement regime. This difference 
produces both the sign reversal and the switching of 
the optimal forcing direction established in Sec.~\ref{s5}
and illustrated in Figs.~(\ref{fig2}) and (\ref{fig3}). 
The optimal forcing direction is therefore determined 
not by the underlying dynamics alone, but by their 
interplay with the forecast horizon and observation 
channel.

While constructive effects of noise have been established
in stochastic resonance and noise-assisted information
transmission \cite{gammaitoni1998,misono1998,stocks2001,
mcdonnell2007,chapeau2010}, as well as in probabilistic
persistence \cite{vijayan2025}, the mechanism identified
here originates from the differential attenuation of
competing Fourier harmonics. It therefore does not require
noise-assisted threshold crossing or transitions between
metastable dynamical states.

An important distinction is that the enhancement concerns 
information accessible through a prescribed future 
observation rather than information contained in the 
complete dynamical state. Since the precursor ensemble 
and observation function remain fixed, the increase in 
predictive mutual information does not imply the creation 
of information by stochastic forcing or a violation of 
the data-processing inequality\cite{shannon1948}. Instead, diffusion modifies the accessibility of precursor information through the terminal observation channel. The persistence of the susceptibility signs and optimal-direction ordering under entropy normalization further demonstrates that these effects are not eliminated by accounting for changes in the marginal event uncertainty. This normalization, however, does not constrain the marginal event probability to remain fixed.

Although the present construction employs an integrable 
two-dimensional rotation, the susceptibility formulation 
is not restricted to integrable dynamics. The deterministic curvature representation in Eq.~(\ref{e18}) connects the conditional probability response to the accumulated curvature of the propagated observation function along deterministic trajectories. From a physical perspective, this curvature determines how stochastic spreading along different phase-space directions modifies the precursor-conditioned event probabilities. In nonlinear systems, deterministic deformation of the observation geometry may generate nonvanishing mixed derivatives and, consequently, off-diagonal susceptibility components.  The optimal forcing directions may therefore exhibit a richer horizon dependence than the coordinate-axis switching demonstrated here.

The theoretical framework is derived for weak additive 
diffusion, fixed precursor-conditioned initial measures, 
and sufficiently smooth probabilistic terminal observations. 
The explicit sign and ordering results are established 
for sufficiently small observation contrast. Extensions 
to discontinuous event indicators, path-dependent 
observables, and noise-dependent invariant measures 
require additional regularity and measure-response 
considerations. Nevertheless, recent investigations of horizon-dependent extreme-event predictability \cite{hallerberg2008,velichko2026} motivate extending the present susceptibility framework to chaotic dynamics and threshold-defined event observations.

Nevertheless, the susceptibility formulation provides 
an analytical basis for investigating such phenomena 
by connecting deterministic evolution, observation 
geometry, and the directional response of predictive 
information. More generally, the results demonstrate 
that the influence of stochastic forcing on predictability 
cannot be understood solely in terms of noise-induced 
uncertainty, but must also account for how diffusion 
reshapes the information accessible through a prescribed 
observation channel.
\section{Conclusions}
We have developed a theoretical framework for 
characterizing the directional response of predictive 
mutual information to weak stochastic forcing at 
prescribed forecast horizons. Under a fixed diffusion 
budget, the first-order information response is governed 
by a symmetric predictive-information susceptibility 
matrix, whose eigenvalues determine the extremal 
responses and whose eigenspaces identify the corresponding 
optimal forcing directions.

An exactly solvable two-dimensional stochastic rotation 
model demonstrates that the same noise covariance can 
enhance predictive information at short forecast horizons 
and suppress it at later horizons, while the optimal 
forcing direction changes with the forecast horizon. 
These effects originate from the differential attenuation 
of competing Fourier harmonics, whereby diffusion reduces 
destructive interference and enhances precursor 
discrimination without amplifying individual modes. 
Both effects persist under entropy normalization in 
the weak-observation-contrast regime.

The present study establishes that event-specific 
predictability is governed not solely by noise intensity, 
but also by its orientation, deterministic evolution, 
forecast horizon, and observation geometry. Rather than 
creating information, stochastic diffusion can modify 
the accessibility of precursor information through a 
prescribed future observation. The susceptibility 
framework provides a general analytical basis for 
investigating horizon-dependent information enhancement 
and directional stochastic control, with potential 
extensions to nonlinear and chaotic dynamical systems.

\bibliographystyle{apsrev4-2}
\bibliography{reference}
\end{document}